\documentclass[journal]{IEEEtran}
\IEEEoverridecommandlockouts

\usepackage{amsmath,amssymb,amsthm}
\usepackage{graphicx}
\graphicspath{{figures/}}
\usepackage{booktabs}
\usepackage{array}
\usepackage{algorithm}
\usepackage{algpseudocode}
\usepackage{cite}

\newtheorem{proposition}{Proposition}

\newcommand{\bb}[1]{\mathbf{#1}}
\newcommand{\hbb}[1]{\tilde{\mathbf{#1}}}
\newcommand{\CC}{\mathbb{C}}
\newcommand{\EE}{\mathbb{E}}

\newcommand{\G}{\mathcal{G}}
\newcommand{\tr}{\mathrm{tr}}

\title{Grouped Vector-Stream RSMA-BIA for MU-MISO Downlink Under Imperfect Intra-Group CSIT}

\author{Qingfeng Zhou, Chanzi Liu, Xinlin Cao, Lisheng Fan %
\thanks{Qingfeng Zhou, Chanzi Liu and Xinlin Cao are with the School of Electrical Engineering and Intelligentization, Dongguan University of Technology, Dongguan, China (e-mail: zhouqf,liucz,caoxl@dgut.edu.cn).}
\thanks{Lisheng Fan is with the
School of Computer Science and Network Engineering,
Guangzhou University,
Guangzhou, China (email: lsfan@gzhu.edu.cn).}}

\begin{document}
\maketitle

\begin{abstract}
We propose a \emph{grouped vector-stream} rate-splitting multiple access and blind interference alignment (RSMA-BIA) framework for a $K$-user $2\times 1$ MISO downlink under imperfect intra-group channel state information at the transmitter (CSIT). Partitioning $K$ users into $J<K$ groups eliminates inter-group interference with zero CSIT over a shortened $(J+1)$-slot supersymbol, while matching $2\times 1$ common and private symbol vectors to the $M=2$ transmit antennas exploits the full-rank $2\times 2$ post-BIA equivalent MIMO channel. Incorporating the exact $\frac{1}{J+1}$ supersymbol pre-log factor, we prove that grouped RSMA-BIA attains sum degrees of freedom (DoF) $\frac{2J}{J+1}<2$ and max-min fairness (MMF) DoF $\frac{2}{(J+1)k_{\max}}$, preventing the zero-MMF-DoF collapse of grouped no-RSMA in overloaded groups ($k_j>2$). We develop a unified $2\times 2$ MIMO sample-average-approximation weighted MMSE (SAA-WMMSE) algorithm via analytic eigendecomposition and simplex duality. Simulations over $0$--$45$~dB show that grouped RSMA-BIA outperforms zero-CSIT pure BIA in sum rate while halving supersymbol length, achieves $7$ times higher MMF rate than grouped no-RSMA (exceeding pure BIA with up to $3$ times shorter supersymbols), and matches joint optimization within $0.01$~bit/s/Hz under decoupled per-group equal power ($P_t/J$) with zero inter-group CSIT sharing.
\end{abstract}


\section{Introduction}
\label{sec:intro}

The relentless densification of multi-user multiple-input single-output (MU-MISO) downlink networks in 5G-Advanced and 6G places multi-user interference (MUI) management at the center of physical-layer design. Conventional downlink multiple-access paradigms sit at two rigid extremes: space-division multiple access (SDMA) relies on linear precoding to treat residual MUI entirely as noise, whereas non-orthogonal multiple access (NOMA) relies on superposition coding and successive interference cancellation (SIC) to fully decode interfering streams~\cite{clerckx2016commag,mao2018rsma}. Both paradigms degrade sharply when channel state information at the transmitter (CSIT) is imperfect or when the number of simultaneously served users exceeds the number of transmit antennas (the overloaded regime). Rate-splitting multiple access (RSMA) has emerged as a flexible, non-orthogonal framework that bridges and generalizes SDMA, NOMA, orthogonal multiple access (OMA), and multicasting by splitting each user's message into a common part and a private part, allowing receivers to partially decode interference via a single SIC layer while treating the remaining interference as noise~\cite{clerckx2016commag,mao2018rsma,clerckx2020wcl,mao2022survey,clerckx2023primer}.

Information-theoretic and algorithmic studies have established the remarkable versatility of RSMA. Under partial or imperfect CSIT, one-layer RSMA achieves the optimal degrees-of-freedom (DoF) region and yields substantial sum-rate gains over SDMA~\cite{joudeh2016rs,joudeh2016robust}. In overloaded multi-group multicast and unicast settings where user fairness is critical, rate splitting prevents the interference saturation of linear beamforming and dramatically improves max-min fairness (MMF)~\cite{joudeh2017mmf}. Further advances have characterized linearly precoded rate splitting for Gaussian MIMO broadcast channels~\cite{li2021rs}, cooperative user relaying~\cite{zhang2021coop}, spectral- and energy-efficiency tradeoffs~\cite{zhou2022seee}, finite-alphabet modulation and coding~\cite{jafarkhani2024mod}, and probabilistic semantic communications~\cite{zhao2025semantic}. Despite these strengths, standard centralized RSMA still faces two scalability challenges as the user population $K$ grows: (i) the base station (BS) must acquire (at least imperfect) CSIT from \emph{all} $K$ users simultaneously, incurring heavy feedback overhead; and (ii) the single global common stream must be decoded by every user in the cell, causing its rate to shrink with $K$.

Blind interference alignment (BIA), pioneered by Jafar~\cite{jafar2012bia}, offers a compelling orthogonal mechanism that manages MUI with \emph{zero CSIT}. By equipping each receiver with a reconfigurable antenna capable of switching among preset radiation-pattern modes across a supersymbol of multiple time slots, BIA creates aligned interference subspaces and achieves $\frac{MK}{M+K-1}$ sum DoF for a $K$-user $M\times 1$ MISO broadcast channel without instantaneous CSIT~\cite{jafar2012bia,zhou2013diophantine,morales2014bia}; in particular, a systematic Diophantine construction for homogeneous $K$-user $2\times 1$ MISO broadcast channels was established in~\cite{zhou2013diophantine}. However, pure BIA suffers from a well-known practical bottleneck: its supersymbol length grows with the number of users (specifically $T_s = K+1$ slots for $M=2$). A large supersymbol imposes stringent channel coherence-time requirements ($T_c \ge K+1$) and introduces a severe $\frac{1}{K+1}$ pre-log rate penalty that degrades finite-SNR performance. To mitigate this overhead, limited symbol-extension BIA was analyzed in~\cite{cha2018bia}, grouped cellular BIA was introduced in~\cite{morales2014bia}, and learning-based robust BIA for fluid-antenna systems was recently explored in~\cite{peng2026grpo}. Very recently, hybrid multiple-access architectures integrating BIA with non-orthogonal schemes have attracted growing interest, including SBMA combining sparse code multiple access (SCMA) with BIA for RF MU-MISO networks~\cite{wu2025sbma}, and BIA with rate splitting (BIA-RS) for optical wireless networks~\cite{qidan2025bia}, where BIA coordinates optical access points and RS handles intra-group MUI under eye-safety constraints.

These complementary strengths and bottlenecks naturally motivate a \emph{grouped RSMA-BIA} architecture for radio-frequency (RF) MU-MISO downlinks:
\begin{itemize}
\item \emph{Compressing the BIA supersymbol without sacrificing zero-CSIT inter-group isolation:} Partitioning $K$ users into $J < K$ groups shortens the supersymbol from $T_s = K+1$ down to $T_s = J+1$ (e.g., from $7$ or $9$ slots down to $3$ or $4$ slots), drastically relaxing coherence-time constraints and boosting the $\frac{1}{J+1}$ pre-log factor while still eliminating all inter-group interference with \emph{zero} CSIT.
\item \emph{Matching the stream dimension to the rank-$2$ post-BIA MIMO channel:} After BIA combining, each user in a $2\times 1$ MISO system observes a full-rank $2\times 2$ equivalent MIMO channel $\hbb{H}_k\in\CC^{2\times 2}$. Upgrading both common and private streams to $2\times 1$ information vectors (precoded by $2\times 2$ matrices) aligns naturally with the $M=2$ transmit antennas and fully exploits both spatial dimensions of $\hbb{H}_k$ for every group—including singletons, without artificial single-stream restrictions.
\item \emph{Resolving overloaded intra-group interference under imperfect CSIT:} Inside each group, only \emph{imperfect} intra-group CSIT is required at the BS. Whenever grouping reduces $J$ such that $k_j > M = 2$ (e.g., $J=2$ with $[3,3]$ for $K=6$ or $[4,4]$ for $K=8$), grouped no-RSMA suffers severe intra-group overload and collapses under max-min fairness, whereas vector RSMA-BIA leverages its $2\times 1$ common stream and SIC to sustain high fairness and strong CSIT-error robustness.
\end{itemize}

To realize this architecture, we build upon the classical MIMO weighted MMSE (WMMSE) equivalence~\cite{christensen2008wmmse,shi2011wmmse} and extend it via sample average approximation (SAA)~\cite{joudeh2016rs} to handle imperfect intra-group CSIT, matrix-valued streams, and both sum-rate and MMF objectives. Our main contributions are summarized as follows:
\begin{enumerate}
\item \textbf{Vector-Stream Grouped RSMA-BIA Model under Imperfect CSIT:} We formulate an exact $2\times 1$ vector-stream grouped RSMA-BIA model for the $K$-user $2\times 1$ MISO downlink with imperfect intra-group CSIT ($\sigma_e^2\ge 0$), explicitly accounting for the semi-unitary BIA combining matrix, the $2\times 2$ full-rank post-BIA MIMO channel, and the exact $\frac{1}{J+1}$ supersymbol pre-log normalization.
\item \textbf{Exact Sum-DoF and Max-Min Fairness DoF Characterization:} We prove that grouped vector-stream RSMA-BIA attains sum DoF $\frac{2J}{J+1}<2$ (strictly obeying the $M=2$ MISO broadcast cut-set bound) and MMF DoF $\frac{2}{(J+1)k_{\max}}$ even in overloaded groups ($k_j>2$), whereas grouped no-RSMA collapses to zero MMF DoF under fixed CSIT error in overloaded groups.
\item \textbf{Fast Unified $2\times 2$ MIMO SAA-WMMSE Algorithm:} We derive a unified SAA-WMMSE solver for both sum-rate maximization and MMF that incorporates all intra-group private-to-private and private-to-common matrix interference-leakage terms, solves the per-group max-min common-stream subproblem via simplex Lagrangian duality, and computes the power multiplier $\mu$ via analytic $2\times 2$ eigendecomposition and safeguarded Newton iterations.
\item \textbf{Decoupled Zero-Inter-Group-CSIT Power Allocation and Insights:} Through five comprehensive simulation studies ($K\in\{6,8\}$, $\sigma_e^2\in[0,0.3]$, $0$--$45$~dB), we show that grouped RSMA-BIA simultaneously outperforms zero-CSIT pure BIA and grouped no-RSMA across practical SNRs—achieving up to $7.4\times$ MMF gain over no-RSMA and $3\times$ supersymbol compression over pure BIA—while decoupled per-group equal power ($P_t/J$) matches joint SAA-WMMSE within $0.01$~bit/s/Hz without any inter-group CSIT sharing.
\end{enumerate}

\emph{Notation:} Bold lower- and upper-case letters denote vectors and matrices, respectively. $(\cdot)^H$, $\tr(\cdot)$, and $\det(\cdot)$ denote Hermitian transpose, trace, and determinant. $\|\cdot\|$ and $\|\cdot\|_F$ denote the Euclidean and Frobenius norms, $|\cdot|$ denotes scalar modulus or set cardinality, and $\EE[\cdot]$ denotes expectation. $\mathcal{CN}(\bb{0},\sigma^2\bb{I})$ represents the circularly symmetric complex Gaussian distribution.

\section{System Model}
\label{sec:model}

\begin{figure*}[t]
\centering
\includegraphics[width=0.94\textwidth]{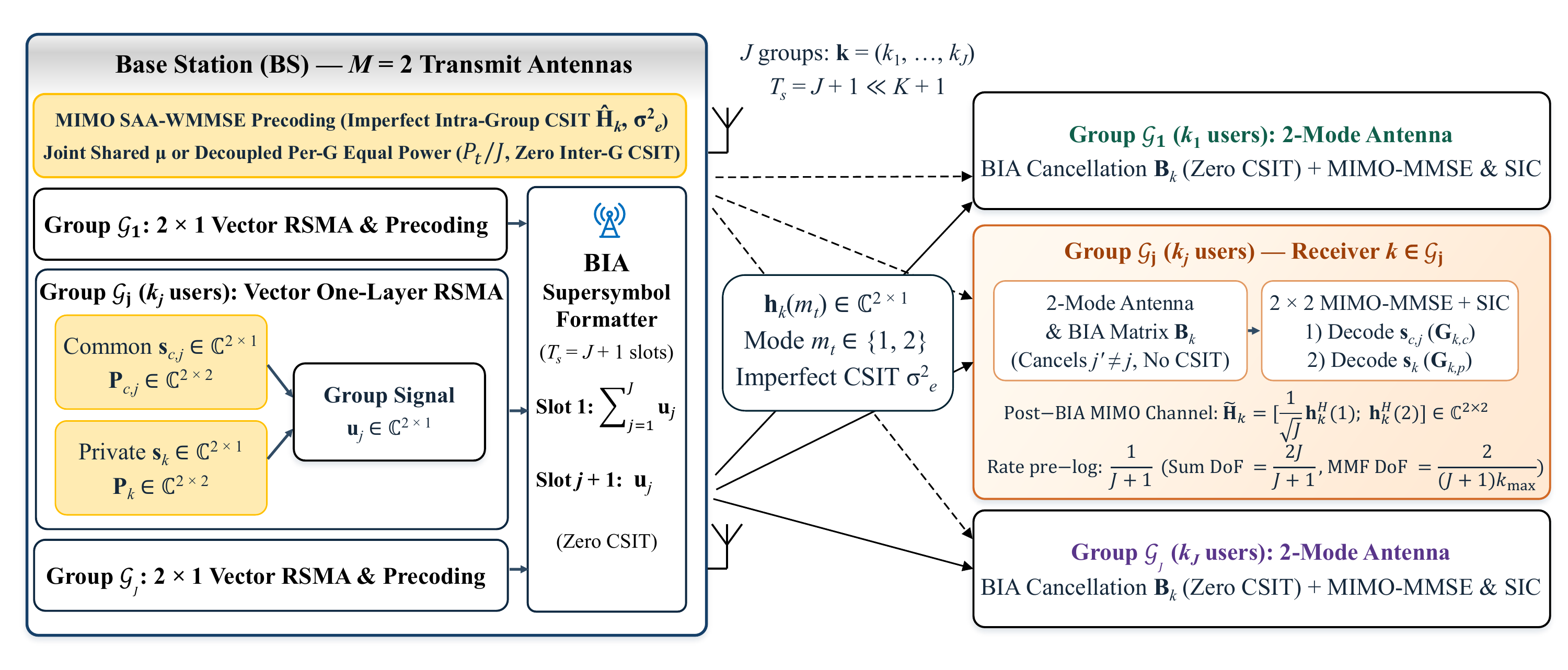}
\caption{System architecture of the proposed grouped $2\times 1$ vector-stream RSMA-BIA framework for a $K$-user $2\times 1$ MISO downlink under imperfect intra-group CSIT. Inter-group interference is removed blindly (zero CSIT) via a $(J+1)$-slot BIA supersymbol and receiver mode-switching matrix $\bb{B}_k$, while intra-group interference over the $2\times 2$ post-BIA MIMO channel $\hbb{H}_k$ is managed by $2\times 1$ vector one-layer RSMA and MIMO SAA-WMMSE precoding.}
\label{fig:sysmodel}
\end{figure*}

\subsection{User Grouping and Vector-Stream Rate Splitting}

Consider a single-subcarrier $K$-user $2\times 1$ MISO downlink, where a BS with $M=2$ transmit antennas serves $K$ users, each equipped with a single reconfigurable antenna capable of switching between $2$ preset radiation-pattern modes~\cite{jafar2012bia,morales2014bia}. As shown in Fig.~\ref{fig:sysmodel}, the $K$ users are partitioned into $J$ non-empty groups $\G_1,\dots,\G_J$ with sizes $k_j = |\G_j|$ and $\sum_{j=1}^J k_j = K$; let $\bb{k}=(k_1,\dots,k_J)$ and $k_{\max} = \max_j k_j$.

To match the $M=2$ transmit antennas and the rank-$2$ post-BIA equivalent channel derived below, we employ \emph{vector-stream one-layer RSMA} within each group $\G_j$. Each user $k\in\G_j$ splits its message into a common part and a private part. The common parts of all users in $\G_j$ are jointly encoded into a $2\times 1$ group common symbol vector $\bb{s}_{c,j}\in\CC^{2\times 1}$, while each user $k$ is assigned a $2\times 1$ private symbol vector $\bb{s}_k\in\CC^{2\times 1}$. All streams are mutually independent with $\EE[\bb{s}_{c,j}\bb{s}_{c,j}^H] = \EE[\bb{s}_k\bb{s}_k^H] = \bb{I}_2$, and are linearly precoded by $2\times 2$ precoding matrices $\bb{P}_{c,j}\in\CC^{2\times 2}$ and $\bb{P}_k\in\CC^{2\times 2}$, respectively. (For any singleton group $k_j=1$, $\bb{P}_k\in\CC^{2\times 2}$ already spans both transmit dimensions, so $\bb{P}_{c,j}=\bb{0}$ without loss of optimality.) The composite transmit vector for group $j$ is
\begin{equation}
\bb{u}_j = \bb{P}_{c,j}\bb{s}_{c,j} + \sum_{k\in\G_j}\bb{P}_k\bb{s}_k \in \CC^{2\times 1}.
\label{eq:uj}
\end{equation}

\subsection{Shortened BIA Supersymbol and Post-Processing}
\label{sec:bia}

Inter-group interference is eliminated blindly over a BIA supersymbol of length $T_s = J+1$ time slots (requiring channel coherence time $T_c \ge J+1$, compared to $K+1$ for pure BIA):
\begin{align}
\bb{x}(1) &= \sum_{j=1}^{J}\bb{u}_j, \label{eq:x1}\\
\bb{x}(t) &= \bb{u}_{t-1}, \qquad t=2,\dots,J+1. \label{eq:xt}
\end{align}
We impose a per-slot peak transmit power constraint $\EE[\|\bb{x}(t)\|^2]\le P_t$ for all $t$, governed by the superposition slot $t=1$:
\begin{equation}
\sum_{j=1}^{J}\|\bb{P}_{c,j}\|_F^2 + \sum_{k=1}^{K}\|\bb{P}_k\|_F^2 \le P_t.
\label{eq:pwr}
\end{equation}

In slot $t$, user $k$ observes $y_k(t) = \bb{h}_k^H(m_t)\bb{x}(t) + z_k(t)$, where $\bb{h}_k(m_t)\in\CC^{2\times 1}$ is the i.i.d.\ Rayleigh channel vector ($[\bb{h}_k(m_t)]_i\sim\mathcal{CN}(0,1)$) under selected antenna mode $m_t\in\{1,2\}$, and $z_k(t)\sim\mathcal{CN}(0,\sigma^2)$ is AWGN. User $k\in\G_j$ selects mode~$2$ in its group's dedicated slot $t=j+1$ and mode~$1$ in all other slots ($t\neq j+1$). Stacking $\bb{y}_k = [y_k(1),\dots,y_k(J+1)]^T\in\CC^{(J+1)\times 1}$ and applying the fixed \emph{semi-unitary} BIA combining matrix $\bb{B}_k\in\CC^{2\times(J+1)}$ ($\bb{B}_k\bb{B}_k^H = \bb{I}_2$),
\begin{equation}
\bb{B}_k =
\begin{bmatrix}
\tfrac{1}{\sqrt{J}} & -\tfrac{1}{\sqrt{J}} & \cdots & 0 & \cdots & -\tfrac{1}{\sqrt{J}} \\[3pt]
0 & 0 & \cdots & 1 & \cdots & 0
\end{bmatrix},
\label{eq:Bk}
\end{equation}
with $0$ in row~$1$ and $1$ in row~$2$ at column $j+1$, removes all inter-group interference $\bb{u}_{j'}$ ($j'\neq j$) with \emph{zero CSIT} while preserving the noise covariance $\tilde{\bb{z}}_k = \bb{B}_k\bb{z}_k \sim \mathcal{CN}(\bb{0},\sigma^2\bb{I}_2)$. The post-BIA $2\times 1$ received vector at user $k\in\G_j$ becomes a decoupled $2\times 2$ MIMO broadcast channel:
\begin{equation}
\tilde{\bb{y}}_k = \bb{B}_k\bb{y}_k = \hbb{H}_k\Big(\bb{P}_{c,j}\bb{s}_{c,j} + \sum_{m\in\G_j}\bb{P}_m\bb{s}_m\Big) + \tilde{\bb{z}}_k \in \CC^{2\times 1},
\label{eq:yk}
\end{equation}
where the full-rank $2\times 2$ equivalent channel matrix is
\begin{equation}
\hbb{H}_k =
\begin{bmatrix}
\frac{1}{\sqrt{J}}\,\bb{h}_k^H(1) \\[4pt]
\bb{h}_k^H(2)
\end{bmatrix} \in \CC^{2\times 2}.
\label{eq:Hk}
\end{equation}

\subsection{Imperfect Intra-Group CSIT Model}
\label{sec:csit_model}

While inter-group BIA requires no CSIT and each receiver is assumed to know its own post-BIA channel $\hbb{H}_k$ (perfect CSIR via local pilots), the BS possesses only \emph{imperfect} intra-group CSIT~\cite{joudeh2016rs,joudeh2016robust}. For each mode $m\in\{1,2\}$, the true channel relates to the BS estimate $\hat{\bb{h}}_k(m)$ via
\begin{equation}
\bb{h}_k(m) = \sqrt{1-\sigma_e^2}\,\hat{\bb{h}}_k(m) + \sqrt{\sigma_e^2}\,\bb{e}_k(m),
\label{eq:csit_err}
\end{equation}
where $\hat{\bb{h}}_k(m), \bb{e}_k(m)\sim\mathcal{CN}(\bb{0},\bb{I}_2)$ are mutually independent, and $\sigma_e^2\in[0,1]$ denotes the normalized CSIT error variance ($\sigma_e^2=0$ corresponds to perfect CSIT; $\sigma_e^2=1$ corresponds to no CSIT). Stacking the two modes yields the post-BIA channel decomposition
\begin{equation}
\hbb{H}_k = \hat{\bb{H}}_k + \Delta\bb{H}_k,
\label{eq:Hk_err}
\end{equation}
where $\hat{\bb{H}}_k = \sqrt{1-\sigma_e^2}\big[\frac{1}{\sqrt{J}}\hat{\bb{h}}_k^H(1);\,\hat{\bb{h}}_k^H(2)\big]$ is known at the BS and $\Delta\bb{H}_k = \sqrt{\sigma_e^2}\big[\frac{1}{\sqrt{J}}\bb{e}_k^H(1);\,\bb{e}_k^H(2)\big]$ is unknown.

\section{Achievable Rates, Problem Formulation, and DoF Analysis}
\label{sec:rate}

\subsection{Exact $2\times 2$ MIMO Achievable Rates}

For any realization of $\hbb{H}_k$, define the intra-group private-plus-noise covariance and private interference-plus-noise covariance at user $k\in\G_j$ as
\begin{align}
\bb{R}_{k,p} &= \sum_{m\in\G_j}\hbb{H}_k\bb{P}_m\bb{P}_m^H\hbb{H}_k^H + \sigma^2\bb{I}_2, \label{eq:Rkp}\\
\bb{R}_{k,\mathrm{int}} &= \bb{R}_{k,p} - \hbb{H}_k\bb{P}_k\bb{P}_k^H\hbb{H}_k^H, \label{eq:Rint}\\
\bb{R}_{k,c} &= \hbb{H}_k\bb{P}_{c,j}\bb{P}_{c,j}^H\hbb{H}_k^H + \bb{R}_{k,p}. \label{eq:Rkc}
\end{align}
User $k$ first decodes the $2\times 1$ common stream $\bb{s}_{c,j}$ treating all intra-group private streams as noise, subtracts it via SIC, and then decodes its $2\times 1$ private stream $\bb{s}_k$. Accounting strictly for the $(J+1)$-slot supersymbol duration, the achievable common and private rates (in bit/s/Hz) are
\begin{align}
R_{k,c}(\hbb{H}_k) &= \frac{1}{J+1}\log_2\det\!\left(\bb{R}_{k,c}\bb{R}_{k,p}^{-1}\right), \label{eq:Rkc_rate}\\
R_{k,p}(\hbb{H}_k) &= \frac{1}{J+1}\log_2\det\!\left(\bb{R}_{k,p}\bb{R}_{k,\mathrm{int}}^{-1}\right). \label{eq:Rkp_rate}
\end{align}
Since $\bb{s}_{c,j}$ must be decoded by all users in $\G_j$, the group common rate is $R_{c,j} = \min_{k\in\G_j} R_{k,c}$, which is split among users as $\sum_{k\in\G_j} c_k \le R_{c,j}$ ($c_k\ge 0$), yielding user $k$'s total rate $R_{k,\mathrm{tot}} = c_k + R_{k,p}$.

Under imperfect CSIT $\hat{\bb{H}} = \{\hat{\bb{H}}_k\}$, the BS designs precoders $\{\bb{P}_{c,j},\bb{P}_k\}$ to optimize the conditional expected performance over $\Delta\bb{H}$ under two fundamental objectives:
\begin{enumerate}
\item \textbf{Ergodic Sum-Rate Maximization (SR):}
\begin{equation}
\begin{aligned}
\max_{\{\bb{P}_{c,j}\},\{\bb{P}_k\}} \;\; & \EE_{\Delta\bb{H}|\hat{\bb{H}}}\!\Bigg[\sum_{j=1}^{J}\min_{k\in\G_j} R_{k,c}(\hbb{H}_k) \\[-4pt]
&\qquad\qquad + \sum_{k=1}^{K} R_{k,p}(\hbb{H}_k)\Bigg]
\end{aligned}
\label{eq:prob_sr}
\end{equation}
subject to~\eqref{eq:pwr}.
\item \textbf{Max-Min Fairness (MMF):}
\begin{equation}
\max_{\{\bb{P}_{c,j}\},\{\bb{P}_k\},\{c_k\ge 0\}} \; \min_{k\in\{1,\dots,K\}} \Big(c_k + \bar{R}_{k,p}\Big)
\label{eq:prob_mmf}
\end{equation}
subject to~\eqref{eq:pwr} and $\sum_{k\in\G_j} c_k \le \min_{m\in\G_j}\bar{R}_{m,c}\;\forall j$, where $\bar{R}_{k,p} = \EE_{\Delta\bb{H}|\hat{\bb{H}}}[R_{k,p}]$ and $\bar{R}_{m,c} = \EE_{\Delta\bb{H}|\hat{\bb{H}}}[R_{m,c}]$.
\end{enumerate}

\subsection{Exact Sum-DoF and Max-Min Fairness DoF}
\label{sec:dof}

\begin{proposition}[Sum-DoF and MMF-DoF of Vector-Stream Grouped RSMA-BIA]
\label{prop:dof}
Consider a $K$-user $2\times 1$ MISO downlink partitioned into $J$ groups with sizes $\bb{k}=(k_1,\dots,k_J)$ and $k_{\max}=\max_j k_j$, operating over a $(J+1)$-slot BIA supersymbol with $2\times 1$ vector streams and fixed imperfect intra-group CSIT variance $\sigma_e^2\in(0,1)$:
\begin{enumerate}
\item \textbf{Sum-DoF:} Both grouped vector RSMA-BIA and grouped vector no-RSMA ($\bb{P}_{c,j}=\bb{0}$) achieve the exact sum DoF
\begin{equation}
\mathrm{DoF}_{\mathrm{sum}} = \frac{2J}{J+1} < 2,
\label{eq:dof_sum}
\end{equation}
strictly respecting the $M=2$ MISO broadcast cut-set bound.
\item \textbf{Max-Min Fairness DoF:} Under grouped vector RSMA-BIA, every group $j$ can deliver $2$ common-stream DoF per supersymbol shared equally among its $k_j$ users, guaranteeing a strictly positive symmetric MMF DoF:
\begin{equation}
\mathrm{DoF}_{\mathrm{MMF}}^{\mathrm{RSMA\text{-}BIA}}(\bb{k}) \ge \frac{2}{(J+1)k_{\max}} > 0.
\label{eq:dof_mmf_rsma}
\end{equation}
By contrast, for any partition containing an overloaded group ($k_{\max}\ge 3$), grouped vector no-RSMA ($\bb{P}_{c,j}=\bb{0}$) cannot spatially separate $k_{\max}\ge 3$ simultaneous private streams in a $2$-dimensional receive space $\CC^2$ under fixed $\sigma_e^2>0$, so its MMF rate saturates at high SNR:
\begin{equation}
\mathrm{DoF}_{\mathrm{MMF}}^{\mathrm{no\text{-}RSMA}}(\bb{k}) = 0 \quad \text{whenever } k_{\max}\ge 3.
\label{eq:dof_mmf_no}
\end{equation}
\item \textbf{Comparison with Zero-CSIT Pure BIA ($J=K$):} Pure BIA achieves $\mathrm{DoF}_{\mathrm{sum}}^{\mathrm{BIA}} = \frac{2K}{K+1}$ and $\mathrm{DoF}_{\mathrm{MMF}}^{\mathrm{BIA}} = \frac{2}{K+1}$ at the cost of a $(K+1)$-slot supersymbol. Notably, for any balanced grouping with $k_{\max} = K/J$,
\begin{equation}
\frac{\mathrm{DoF}_{\mathrm{MMF}}^{\mathrm{RSMA\text{-}BIA}}}{\mathrm{DoF}_{\mathrm{MMF}}^{\mathrm{BIA}}} = \frac{K+1}{(J+1)(K/J)} = \frac{J(K+1)}{K(J+1)},
\end{equation}
which approaches $1$ (e.g., $\frac{2}{9}$ vs.\ $\frac{2}{7}$ for $K=6, J=2$, and $\frac{2}{12}$ vs.\ $\frac{2}{9}$ for $K=8, J=2$) while cutting the supersymbol length from $K+1$ down to $J+1$ and delivering substantially higher finite-SNR rate due to reduced $\frac{1}{J+1}$ pre-log overhead!
\end{enumerate}
\end{proposition}

\begin{IEEEproof}
(1) Since $\hbb{H}_k\in\CC^{2\times 2}$ has rank~$2$ almost surely and each receiver has perfect CSIR, transmitting $2$ independent symbols per group (either to a single user via $\bb{P}_{k^\star}\in\CC^{2\times 2}$ or $1$ symbol each to $2$ users) is linearly separable at the receiver regardless of $\sigma_e^2$, achieving $2$ DoF per group and $\frac{2J}{J+1}$ total DoF over $J+1$ slots; no scheme can exceed $2$ DoF per group since $M=2$. (2) Under RSMA-BIA, setting $\bb{P}_k=\bb{0}$ and transmitting an isotropic $2\times 1$ common stream $\bb{P}_{c,j}\propto \bb{I}_2$ yields $R_{k,c} = \frac{1}{J+1}\log_2\det(\bb{I}_2 + \frac{P_j}{2\sigma^2}\hbb{H}_k\hbb{H}_k^H) = \frac{2}{J+1}\log_2\mathrm{SNR} + O(1)$ at every $k\in\G_j$, which split equally gives $\frac{2}{(J+1)k_j}$ DoF per user, hence~\eqref{eq:dof_mmf_rsma}. Conversely, under no-RSMA in a group with $k_j\ge 3$ active users, every user receives at least $k_j-1 \ge 2$ interfering streams in $\CC^2$; because $\sigma_e^2>0$ prevents transmitter-side zero-forcing and a $2$-dimensional receiver cannot null $\ge 2$ linearly independent interferers while retaining signal power, at least one user is strictly interference-limited as $\sigma^2\to 0$, proving~\eqref{eq:dof_mmf_no}.
\end{IEEEproof}

Proposition~\ref{prop:dof} explains a profound structural distinction: under unweighted sum-rate maximization with $2\times 1$ streams, grouped RSMA-BIA and no-RSMA share the same sum-DoF $\frac{2J}{J+1}$ (so RSMA provides a finite-SNR robustness gain); under \emph{max-min fairness} with shortened supersymbols ($k_{\max}\ge 3$), however, RSMA provides an \emph{unbounded high-SNR gain} over no-RSMA while simultaneously outperforming zero-CSIT pure BIA across the practical SNR range.

\section{Unified $2\times 2$ MIMO SAA-WMMSE Algorithm}
\label{sec:wmmse}

To solve~\eqref{eq:prob_sr} and~\eqref{eq:prob_mmf} under imperfect CSIT, we combine Sample Average Approximation (SAA)~\cite{joudeh2016rs} with MIMO-WMMSE~\cite{christensen2008wmmse,shi2011wmmse}. Given $\hat{\bb{H}}_k$, the BS generates $N_{\mathrm{SAA}}$ independent channel realizations $\hbb{H}_k^{(s)} = \hat{\bb{H}}_k + \Delta\bb{H}_k^{(s)}$ ($s=1,\dots,N_{\mathrm{SAA}}$) according to~\eqref{eq:csit_err} and approximates the conditional expectation by the sample average $\frac{1}{N_{\mathrm{SAA}}}\sum_{s=1}^{N_{\mathrm{SAA}}}(\cdot)$.

\subsection{Exact $2\times 2$ Matrix MMSE Equalizers and Weights}

For each sample $s$ and user $k\in\G_j$, the optimal $2\times 2$ linear MMSE receive equalizers for $\bb{s}_k$ and $\bb{s}_{c,j}$ are
\begin{align}
\bb{G}_{k,p}^{(s)} &= \bb{P}_k^H\big(\hbb{H}_k^{(s)}\big)^H\big(\bb{R}_{k,p}^{(s)}\big)^{-1} \in \CC^{2\times 2}, \label{eq:Gp}\\
\bb{G}_{k,c}^{(s)} &= \bb{P}_{c,j}^H\big(\hbb{H}_k^{(s)}\big)^H\big(\bb{R}_{k,c}^{(s)}\big)^{-1} \in \CC^{2\times 2}. \label{eq:Gc}
\end{align}
The corresponding $2\times 2$ minimum MSE matrices and optimal WMMSE weight matrices are
\begin{align}
\bb{E}_{k,p}^{(s)} &= \bb{I}_2 - \bb{G}_{k,p}^{(s)}\hbb{H}_k^{(s)}\bb{P}_k, & \bb{W}_{k,p}^{(s)} &= \big(\bb{E}_{k,p}^{(s)}\big)^{-1}, \label{eq:Wp}\\
\bb{E}_{k,c}^{(s)} &= \bb{I}_2 - \bb{G}_{k,c}^{(s)}\hbb{H}_k^{(s)}\bb{P}_{c,j}, & \bb{W}_{k,c}^{(s)} &= \big(\bb{E}_{k,c}^{(s)}\big)^{-1}. \label{eq:Wc}
\end{align}
By the MIMO WMMSE identity~\cite{christensen2008wmmse,shi2011wmmse}, maximizing $\ln\det\big((\bb{E})^{-1}\big)$ is equivalent to minimizing $\tr(\bb{W}\bb{E}) - \ln\det(\bb{W})$.

\subsection{Closed-Form $2\times 2$ Precoder Update via Simplex Duality}

Let $\alpha_k > 0$ denote the user priority weight ($\alpha_k = 1$ for sum-rate maximization; iteratively updated for MMF below), and let $w_{c,j} > 0$ denote group $j$'s common-stream priority weight ($w_{c,j} = 1$ for sum-rate). Introducing dual multipliers $\lambda_k\ge 0$ ($\sum_{k\in\G_j}\lambda_k = 1$) for the per-group epigraph constraint on $\max_{k\in\G_j}\bar{\xi}_{k,c}$ (where $\bar{\xi}_{k,c} = \frac{1}{N_{\mathrm{SAA}}}\sum_s [\tr(\bb{W}_{k,c}^{(s)}\bb{E}_{k,c}^{(s)}) - \ln\det(\bb{W}_{k,c}^{(s)})]$) and $\mu\ge 0$ for the total power constraint~\eqref{eq:pwr}, the SAA-averaged $2\times 2$ quadratic matrices are
\begin{align}
\bb{A}_{c,j}(\boldsymbol{\lambda}) &= \frac{w_{c,j}}{N_{\mathrm{SAA}}}\sum_{s=1}^{N_{\mathrm{SAA}}}\sum_{k\in\G_j}\lambda_k \big(\bb{T}_{k,c}^{(s)}\big)\bb{W}_{k,c}^{(s)}\big(\bb{T}_{k,c}^{(s)}\big)^H, \label{eq:Ac}\\
\bb{B}_{c,j}(\boldsymbol{\lambda}) &= \frac{w_{c,j}}{N_{\mathrm{SAA}}}\sum_{s=1}^{N_{\mathrm{SAA}}}\sum_{k\in\G_j}\lambda_k \bb{T}_{k,c}^{(s)}\bb{W}_{k,c}^{(s)}, \label{eq:Bc}\\
\bb{A}_{p,j}(\boldsymbol{\lambda}) &= \bb{A}_{c,j}(\boldsymbol{\lambda}) \nonumber\\
&\quad + \frac{1}{N_{\mathrm{SAA}}}\sum_{s=1}^{N_{\mathrm{SAA}}}\sum_{m\in\G_j}\alpha_m \bb{T}_{m,p}^{(s)}\bb{W}_{m,p}^{(s)}\big(\bb{T}_{m,p}^{(s)}\big)^H, \label{eq:Ap}\\
\bb{B}_{p,k} &= \frac{\alpha_k}{N_{\mathrm{SAA}}}\sum_{s=1}^{N_{\mathrm{SAA}}}\bb{T}_{k,p}^{(s)}\bb{W}_{k,p}^{(s)}, \label{eq:Bp}
\end{align}
where $\bb{T}_{k,p}^{(s)} = (\hbb{H}_k^{(s)})^H(\bb{G}_{k,p}^{(s)})^H\in\CC^{2\times 2}$ and $\bb{T}_{k,c}^{(s)} = (\hbb{H}_k^{(s)})^H(\bb{G}_{k,c}^{(s)})^H\in\CC^{2\times 2}$. Crucially, $\bb{A}_{p,j}(\boldsymbol{\lambda})$ is shared across all users $k\in\G_j$ and captures \emph{all} intra-group private-to-private and private-to-common matrix interference leakage. The closed-form $2\times 2$ optimal precoders are
\begin{align}
\bb{P}_{c,j} &= \big(\bb{A}_{c,j}(\boldsymbol{\lambda}) + \mu\bb{I}_2\big)^{-1}\bb{B}_{c,j}(\boldsymbol{\lambda}), \label{eq:Pc_upd}\\
\bb{P}_k &= \big(\bb{A}_{p,j}(\boldsymbol{\lambda}) + \mu\bb{I}_2\big)^{-1}\bb{B}_{p,k}, \qquad \forall k\in\G_j. \label{eq:Pk_upd}
\end{align}

\textbf{Fast $\mu$, $\boldsymbol{\lambda}$, and MMF Weight Updates:} Because every $\bb{A}\in\{\bb{A}_{c,j},\bb{A}_{p,j}\}$ is $2\times 2$ Hermitian Positive Semi-Defined (PSD), its analytic eigendecomposition $\bb{A} = \bb{U}\operatorname{diag}(\ell_1,\ell_2)\bb{U}^H$ reduces the total Frobenius power $\|\bb{P}\|_F^2$ to a scalar rational sum $P(\mu)=\sum_i c_i/(\ell_i+\mu)^2$ with $c_i = \|\bb{u}_i^H\bb{B}\|_F^2$, solved to $10^{-9}$ accuracy in $<10$ safeguarded Newton steps. The simplex dual multipliers $\lambda_k$ are updated via scale-normalized mirror ascent:
\begin{align}
\lambda_k &\leftarrow \frac{\lambda_k\exp(\eta\,\tilde{\xi}_{k,c})}{\sum_{m\in\G_j}\lambda_m\exp(\eta\,\tilde{\xi}_{m,c})}, \label{eq:lam_upd}\\
\tilde{\xi}_{k,c} &= \frac{\bar{\xi}_{k,c}-\max_m\bar{\xi}_{m,c}}{\max_m\bar{\xi}_{m,c}-\min_m\bar{\xi}_{m,c}}. \nonumber
\end{align}
For the \emph{MMF objective}~\eqref{eq:prob_mmf}, we compute each group's optimal common-rate water-filling level $\bar{R}_{k,\mathrm{tot}}$ over $\{\bar{R}_{m,p}\}_{m\in\G_j}$ and smoothly boost the weights of bottleneck users via inverse-rate reweighting $\alpha_k \leftarrow (1-\beta)\alpha_k + \beta\,\frac{K/(\bar{R}_{k,\mathrm{tot}}+\epsilon)}{\sum_m 1/(\bar{R}_{m,\mathrm{tot}}+\epsilon)}$ with $w_{c,j}=\max_{k\in\G_j}\alpha_k$. For sum-rate maximization, a causal BS-side check compares the SAA expected sum rate against the no-RSMA feasible point ($\bb{P}_{c,j}=\bb{0}$) using only $\{\hbb{H}_k^{(s)}\}$, ensuring RSMA never suffers local-optimum degradation. The full procedure is listed in Algorithm~\ref{alg:saa_wmmse}; every matrix inversion and eigendecomposition is $2\times 2$ ($O(1)$), so each outer iteration costs only $O(N_{\mathrm{SAA}}\sum_{j=1}^J k_j^2)$ operations.

\begin{algorithm}[t]
\caption{Unified $2\times 2$ MIMO SAA-WMMSE for Grouped RSMA-BIA}
\label{alg:saa_wmmse}
\begin{algorithmic}[1]
\Require Estimates $\{\hat{\bb{H}}_k\}$, error variance $\sigma_e^2$, groups $\{\G_j\}$, power $P_t$, noise $\sigma^2$, objective $\in\{\mathrm{SR},\mathrm{MMF}\}$, iterations $T$.
\Ensure Precoders $\{\bb{P}_{c,j}\}_{j=1}^{J}$, $\{\bb{P}_k\}_{k=1}^{K}$.
\State Generate $N_{\mathrm{SAA}}$ channel samples $\{\hbb{H}_k^{(s)}\}_{s=1}^{N_{\mathrm{SAA}}}$ via~\eqref{eq:csit_err}.
\State Initialize $\{\bb{P}_{c,j},\bb{P}_k\}$ via orthogonalized SVD of $\hat{\bb{H}}_k$; set $\lambda_k=1/|\G_j|$, $\alpha_k=1$, $w_{c,j}=1$.
\For{$t=1$ to $T$}
  \For{each sample $s=1,\dots,N_{\mathrm{SAA}}$, group $j$, user $k\in\G_j$}
    \State Compute $\bb{G}_{k,p}^{(s)},\bb{G}_{k,c}^{(s)}$ via~\eqref{eq:Gp}--\eqref{eq:Gc} and $\bb{W}_{k,p}^{(s)},\bb{W}_{k,c}^{(s)}$ via~\eqref{eq:Wp}--\eqref{eq:Wc}.
  \EndFor
  \State Assemble SAA matrices $\bb{A}_{c,j},\bb{B}_{c,j},\bb{A}_{p,j},\bb{B}_{p,k}$ via~\eqref{eq:Ac}--\eqref{eq:Bp}.
  \State Find $\mu\ge 0$ via analytic $2\times 2$ eigendecomposition and safeguarded Newton so~\eqref{eq:pwr} holds with equality.
  \State Update $\bb{P}_{c,j},\bb{P}_k$ via~\eqref{eq:Pc_upd}--\eqref{eq:Pk_upd}.
  \State Update $\lambda_k$ via~\eqref{eq:lam_upd} (and $\alpha_k, w_{c,j}$ if objective is MMF).
\EndFor
\State \Return best SAA-evaluated precoders $\{\bb{P}_{c,j}\}, \{\bb{P}_k\}$.
\end{algorithmic}
\end{algorithm}

\subsection{Decoupled Per-Group Equal Power Allocation ($P_t/J$)}
\label{sec:decoupled}

Although Algorithm~\ref{alg:saa_wmmse} couples the $J$ groups through the single Lagrange multiplier $\mu$, BIA has already removed all inter-group interference. Therefore, assigning a fixed equal power budget $P_j = P_t/J$ to each group $j$ \emph{completely decouples the problem into $J$ independent intra-group SAA-WMMSE subproblems}. Each group requires \emph{only its own imperfect intra-group CSIT}—requiring \emph{zero inter-group CSIT sharing}. For completeness, we also compare against per-user equal power ($P_t/K$, where each user's Frobenius budget is fixed at $P_t/(2K)$ for its private stream and $k_j P_t/(2K)$ for the group common stream while directions are updated by SAA-WMMSE).

\section{Numerical Results}
\label{sec:sim}

We evaluate $K\in\{6,8\}$ users over i.i.d.\ Rayleigh fading with $P_t=1$ and $\sigma^2=P_t/10^{\mathrm{SNR}/10}$ across $\mathrm{SNR}\in[0,45]$~dB. The BS runs Algorithm~\ref{alg:saa_wmmse} using only imperfect intra-group CSIT $\hat{\bb{H}}_k$ (default $\sigma_e^2=0.1$, $N_{\mathrm{SAA}}=10$--$12$, $T=24$--$28$), while all reported rates are evaluated on the \emph{true} channels $\hbb{H}_k$ and averaged over independent Rayleigh realizations ($N=80$ for Experiment~1; $N=50$ for Experiments~2--5). As our zero-CSIT benchmark, \emph{Pure BIA ($J=K, T_s=K+1$)} transmits isotropic $2\times 1$ streams $\bb{P}_k = \sqrt{P_t/(2K)}\bb{I}_2$ with \emph{zero} CSIT.

\subsection{Experiment 1: SAA-WMMSE Convergence and Optimal Group Count}
\label{sec:sim1}

\begin{figure*}[t]
\centering
\includegraphics[width=0.92\textwidth]{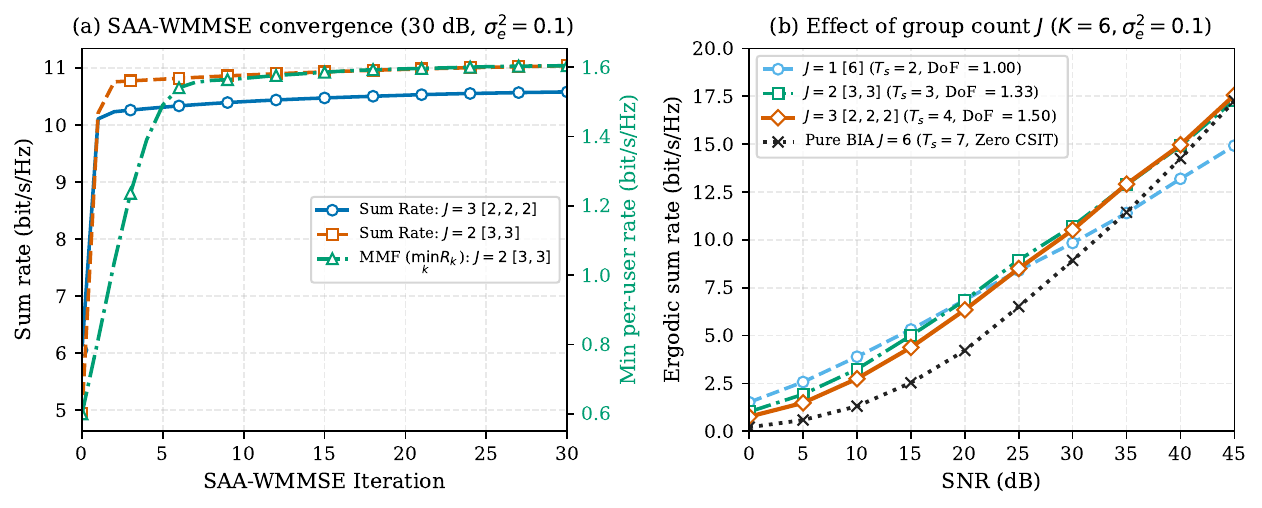}
\caption{(a) Convergence of Algorithm~\ref{alg:saa_wmmse} at $\mathrm{SNR}=30$~dB, $\sigma_e^2=0.1$ for both sum rate ($J=2,3$) and MMF ($J=2, [3,3]$). (b) Effect of group count $J\in\{1,2,3,6\}$ on ergodic sum rate for $K=6$ under imperfect CSIT ($\sigma_e^2=0.1$) compared against zero-CSIT pure BIA ($T_s=7$).}
\label{fig:conv_groupJ}
\end{figure*}

Fig.~\ref{fig:conv_groupJ}(a) confirms that Algorithm~\ref{alg:saa_wmmse} converges rapidly and monotonically within $10$--$15$ iterations for both sum-rate and MMF objectives under imperfect CSIT. Fig.~\ref{fig:conv_groupJ}(b) reveals the fundamental supersymbol-length vs.\ DoF tradeoff for $K=6$:
\begin{itemize}
\item At low SNR ($0$--$15$~dB), smaller $J$ ($J=1, T_s=2$ and $J=2, T_s=3$) dominates because the $\frac{1}{J+1}$ pre-log overhead is minimized.
\item Across the practical mid-to-high SNR regime ($20$--$45$~dB), grouped RSMA-BIA with $J=2$ ($T_s=3$) and $J=3$ ($T_s=4$) \emph{strictly outperforms both $J=1$ RSMA and zero-CSIT pure BIA ($J=6, T_s=7$)} (e.g., at $30$~dB, $J=2$ reaches $10.72$ and $J=3$ reaches $10.52$~bit/s/Hz versus $8.92$ for pure BIA), while cutting the supersymbol duration by $43\%$--$57\%$.
\end{itemize}

\subsection{Experiment 2: Sum Rate vs.\ Max-Min Fairness ($K=6, \sigma_e^2=0.1$)}
\label{sec:sim2}

\begin{figure*}[t]
\centering
\includegraphics[width=0.92\textwidth]{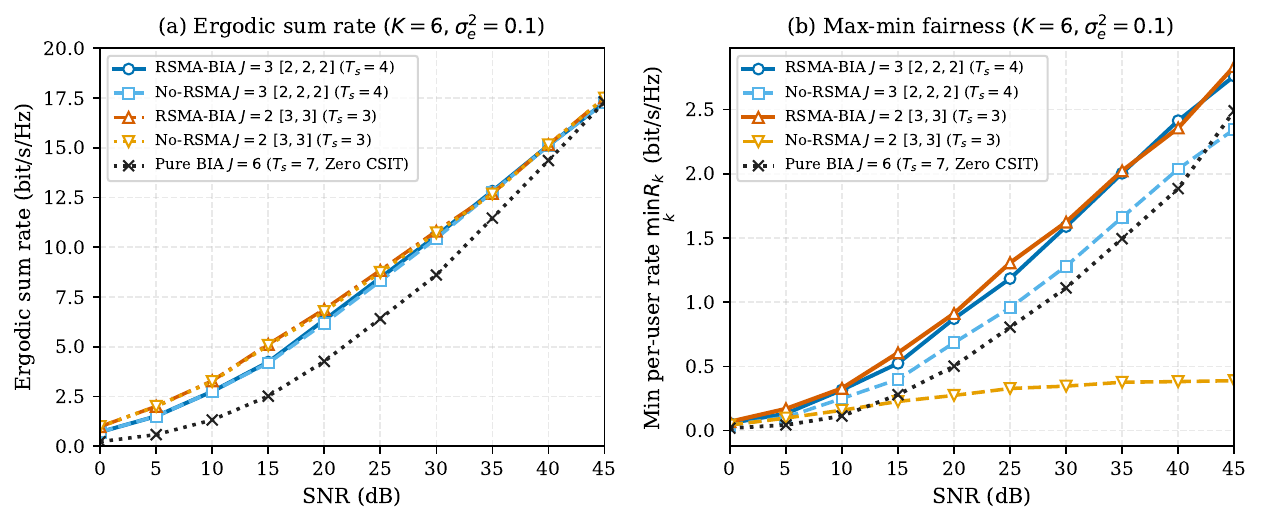}
\caption{Comparison of grouped vector RSMA-BIA, grouped no-RSMA, and zero-CSIT pure BIA for $K=6$ under imperfect intra-group CSIT ($\sigma_e^2=0.1$): (a) ergodic sum rate; (b) max-min per-user fairness $\min_k R_k$.}
\label{fig:k6}
\end{figure*}

\begin{table}[t]
\centering
\caption{$K=6$ Sum Rate and Max-Min Fairness (bit/s/Hz, $\sigma_e^2=0.1$)}
\label{tab:k6}
\scriptsize
\setlength{\tabcolsep}{2.5pt}
\begin{tabular}{c | c c c | c c c}
\toprule
SNR & \multicolumn{3}{c|}{Sum Rate ($J=3$ vs.\ Pure BIA)} & \multicolumn{3}{c}{MMF $\min_k R_k$ ($J=2$ vs.\ Pure BIA)} \\
(dB) & RSMA & No-RSMA & Pure BIA & RSMA & No-RSMA & Pure BIA \\
 & ($T_s=4$) & ($T_s=4$) & ($T_s=7$) & ($T_s=3$) & ($T_s=3$) & ($T_s=7$) \\
\midrule
$0$  & $0.715$ & $0.715$ & $0.233$ & $\mathbf{0.070}$ & $0.043$ & $0.019$ \\
$10$ & $2.753$ & $2.748$ & $1.322$ & $\mathbf{0.329}$ & $0.159$ & $0.114$ \\
$20$ & $6.343$ & $6.186$ & $4.265$ & $\mathbf{0.912}$ & $0.274$ & $0.501$ \\
$30$ & $10.577$ & $10.449$ & $8.605$ & $\mathbf{1.624}$ & $0.347$ & $1.112$ \\
$40$ & $15.118$ & $15.098$ & $14.360$ & $\mathbf{2.357}$ & $0.382$ & $1.885$ \\
$45$ & $17.279$ & $17.273$ & $17.298$ & $\mathbf{2.837}$ & $0.389$ & $2.491$ \\
\bottomrule
\end{tabular}
\end{table}

Fig.~\ref{fig:k6} and Table~\ref{tab:k6} directly validate Proposition~\ref{prop:dof}:
\begin{itemize}
\item Sum Rate [Fig.~\ref{fig:k6}(a)]: With $2\times 1$ vector streams and perfect CSIR, grouped RSMA-BIA and grouped no-RSMA attain the same $\frac{2J}{J+1}$ DoF, with RSMA providing a consistent finite-SNR margin (e.g., $+0.16$~bit/s/Hz at $20$~dB for $J=3$). Both outperform zero-CSIT pure BIA by up to $+2.1$~bit/s/Hz across $0$--$40$~dB while using $T_s=3$ or $4$ slots instead of $7$.
\item Max-Min Fairness [Fig.~\ref{fig:k6}(b)]: When grouping compresses the supersymbol to $T_s=3$ ($J=2, [3,3]$, overloaded with $k_j=3>M=2$), \emph{grouped no-RSMA saturates completely at $0.389$~bit/s/Hz} ($\mathrm{DoF}_{\mathrm{MMF}}=0$). In remarkable contrast, \textbf{grouped RSMA-BIA ($J=2, T_s=3$) climbs linearly to $2.837$~bit/s/Hz at $45$~dB—a $7.3\times$ gain over grouped no-RSMA—and strictly beats zero-CSIT pure BIA ($2.491$~bit/s/Hz, $T_s=7$) across the entire $0$--$45$~dB range while cutting supersymbol duration by $57\%$.} Even in the critically loaded $J=3$ ($[2,2,2]$) partition, RSMA-BIA beats no-RSMA by $+0.43$~bit/s/Hz at $45$~dB because imperfect CSIT degrades private-stream fairness.
\end{itemize}

\subsection{Experiment 3: Sensitivity to Intra-Group CSIT Error ($\sigma_e^2\in[0,0.3]$)}
\label{sec:sim3}

\begin{figure*}[t]
\centering
\includegraphics[width=0.92\textwidth]{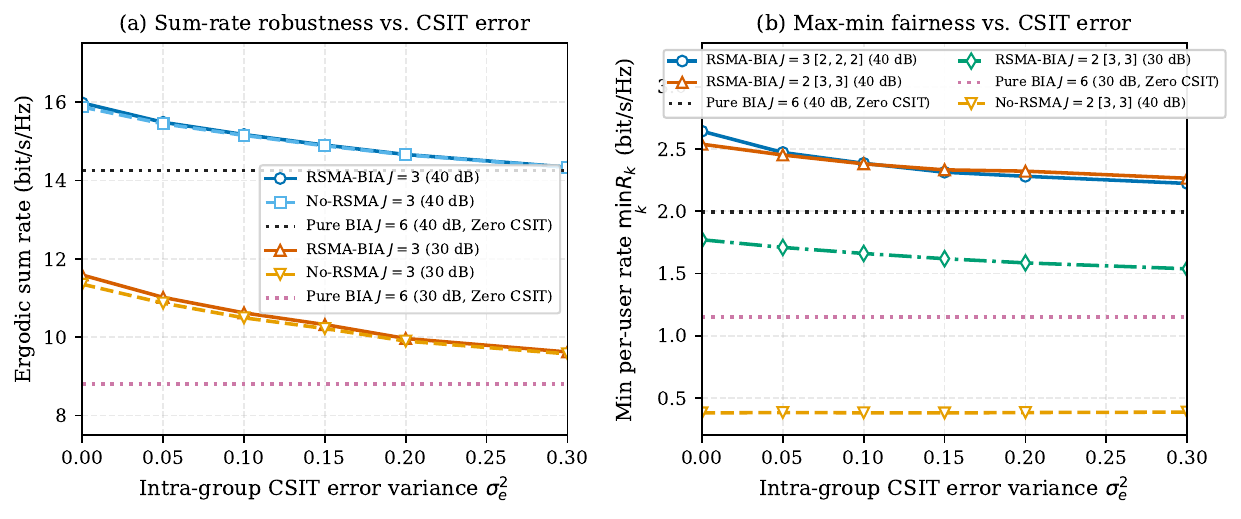}
\caption{Robustness to intra-group CSIT error variance $\sigma_e^2\in[0,0.30]$ at $\mathrm{SNR}\in\{30,40\}$~dB ($K=6$): (a) ergodic sum rate ($J=3$ vs.\ zero-CSIT pure BIA); (b) max-min fairness ($J=2,3$ vs.\ zero-CSIT pure BIA).}
\label{fig:csit}
\end{figure*}

\begin{table}[t]
\centering
\caption{Impact of CSIT Error $\sigma_e^2$ at $\mathrm{SNR}=40$~dB ($K=6$, bit/s/Hz)}
\label{tab:csit}
\scriptsize
\setlength{\tabcolsep}{2.5pt}
\begin{tabular}{c | c c c | c c c}
\toprule
$\sigma_e^2$ & \multicolumn{3}{c|}{Sum Rate ($J=3$ vs.\ BIA)} & \multicolumn{3}{c}{MMF $\min_k R_k$ ($J=2$ vs.\ BIA)} \\
 & RSMA & No-RSMA & Pure BIA & RSMA & No-RSMA & Pure BIA \\
\midrule
$0.00$ & $15.979$ & $15.876$ & $14.253$ & $\mathbf{2.539}$ & $0.379$ & $1.994$ \\
$0.05$ & $15.485$ & $15.447$ & $14.253$ & $\mathbf{2.452}$ & $0.382$ & $1.994$ \\
$0.10$ & $15.172$ & $15.152$ & $14.253$ & $\mathbf{2.381}$ & $0.380$ & $1.994$ \\
$0.15$ & $14.903$ & $14.885$ & $14.253$ & $\mathbf{2.333}$ & $0.379$ & $1.994$ \\
$0.20$ & $14.663$ & $14.654$ & $14.253$ & $\mathbf{2.323}$ & $0.382$ & $1.994$ \\
$0.30$ & $14.341$ & $14.336$ & $14.253$ & $\mathbf{2.265}$ & $0.386$ & $1.994$ \\
\bottomrule
\end{tabular}
\end{table}

Fig.~\ref{fig:csit} and Table~\ref{tab:csit} sweep $\sigma_e^2$ from $0$ (perfect CSIT) up to $0.30$ (severe $30\%$ CSIT error). Even at $\sigma_e^2=0.30$, grouped RSMA-BIA ($J=3$) maintains a higher sum rate than zero-CSIT pure BIA at both $30$ and $40$~dB ($14.34$ vs.\ $14.25$~bit/s/Hz at $40$~dB). More remarkably, in Fig.~\ref{fig:csit}(b), grouped RSMA-BIA's MMF rate ($J=2, [3,3]$) drops by only $10.8\%$ across the entire $\sigma_e^2\in[0,0.30]$ range ($2.539\to 2.265$~bit/s/Hz at $40$~dB), staying strictly above zero-CSIT pure BIA ($1.994$~bit/s/Hz) and nearly $6\times$ above collapsed grouped no-RSMA ($0.386$~bit/s/Hz).

\subsection{Experiment 4: Scaling to $K=8$ and Partition Design}
\label{sec:sim4}

\begin{figure*}[t]
\centering
\includegraphics[width=0.92\textwidth]{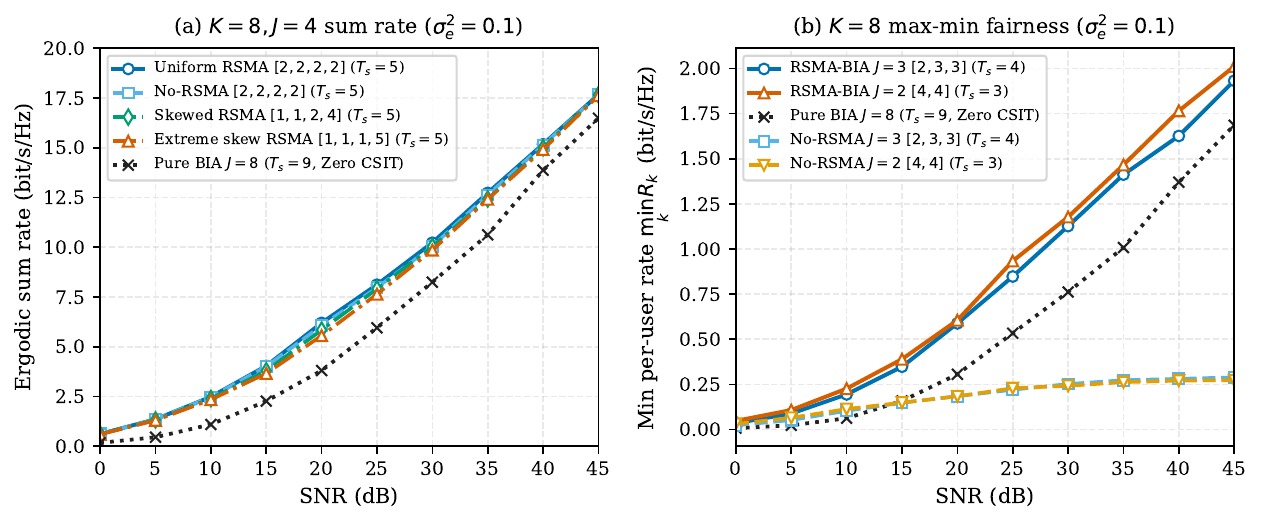}
\caption{Scaling to $K=8$ ($\sigma_e^2=0.1$): (a) sum rate across uniform and skewed partitions at $J=4$ ($T_s=5$) versus pure BIA ($J=8, T_s=9$); (b) max-min fairness for $J=2$ ($[4,4], T_s=3$) and $J=3$ ($[2,3,3], T_s=4$) versus pure BIA ($T_s=9$).}
\label{fig:k8}
\end{figure*}

\begin{table}[t]
\centering
\caption{$K=8$ Sum Rate ($J=4$) and Max-Min Fairness (bit/s/Hz, $\sigma_e^2=0.1$)}
\label{tab:k8}
\scriptsize
\setlength{\tabcolsep}{2.4pt}
\begin{tabular}{c | c c c | c c c}
\toprule
SNR & \multicolumn{3}{c|}{Sum Rate ($J=4, T_s=5$ vs.\ BIA)} & \multicolumn{3}{c}{MMF $\min_k R_k$ (RSMA vs.\ BIA)} \\
(dB) & $[2,2,2,2]$ & $[1,1,1,5]$ & Pure BIA & $J=3$ & $J=2$ & Pure BIA \\
 & RSMA & RSMA & ($T_s=9$) & $[2,3,3]$ & $[4,4]$ & ($T_s=9$) \\
\midrule
$0$  & $0.619$ & $0.601$ & $0.173$ & $0.035$ & $\mathbf{0.048}$ & $0.007$ \\
$10$ & $2.485$ & $2.341$ & $1.096$ & $0.195$ & $\mathbf{0.227}$ & $0.063$ \\
$20$ & $6.200$ & $5.561$ & $3.805$ & $0.588$ & $\mathbf{0.605}$ & $0.306$ \\
$30$ & $10.231$ & $9.861$ & $8.249$ & $1.127$ & $\mathbf{1.178}$ & $0.762$ \\
$40$ & $15.179$ & $14.916$ & $13.873$ & $1.626$ & $\mathbf{1.765}$ & $1.370$ \\
$45$ & $17.672$ & $17.621$ & $16.489$ & $1.932$ & $\mathbf{2.012}$ & $1.686$ \\
\bottomrule
\end{tabular}
\end{table}

Fig.~\ref{fig:k8} and Table~\ref{tab:k8} show that the benefits of grouped RSMA-BIA \emph{amplify} as $K$ scales to $8$ (where pure BIA requires $T_s=9$ slots):
\begin{itemize}
\item In Fig.~\ref{fig:k8}(a) ($J=4, T_s=5$), balanced grouping $[2,2,2,2]$ consistently outperforms skewed partitions ($[1,1,2,4]$ and $[1,1,1,5]$) by maximizing multi-user diversity across groups, and beats pure BIA ($T_s=9$) across the entire $0$--$45$~dB range ($17.67$ vs.\ $16.49$~bit/s/Hz at $45$~dB).
\item In Fig.~\ref{fig:k8}(b), both $J=2$ ($[4,4], T_s=3$) and $J=3$ ($[2,3,3], T_s=4$) grouped RSMA-BIA strictly beat zero-CSIT pure BIA ($T_s=9$) at every SNR—with $J=2$ ($[4,4]$) reaching $2.012$~bit/s/Hz at $45$~dB versus $1.686$ for pure BIA ($+19.3\%$ higher MMF rate with a \textbf{$3\times$ shorter supersymbol}) and $0.273$ for grouped no-RSMA (\textbf{$7.4\times$ gain}).
\end{itemize}

\subsection{Experiment 5: Decoupled Per-Group Equal Power ($P_t/J$)}
\label{sec:sim5}

\begin{figure*}[t]
\centering
\includegraphics[width=0.92\textwidth]{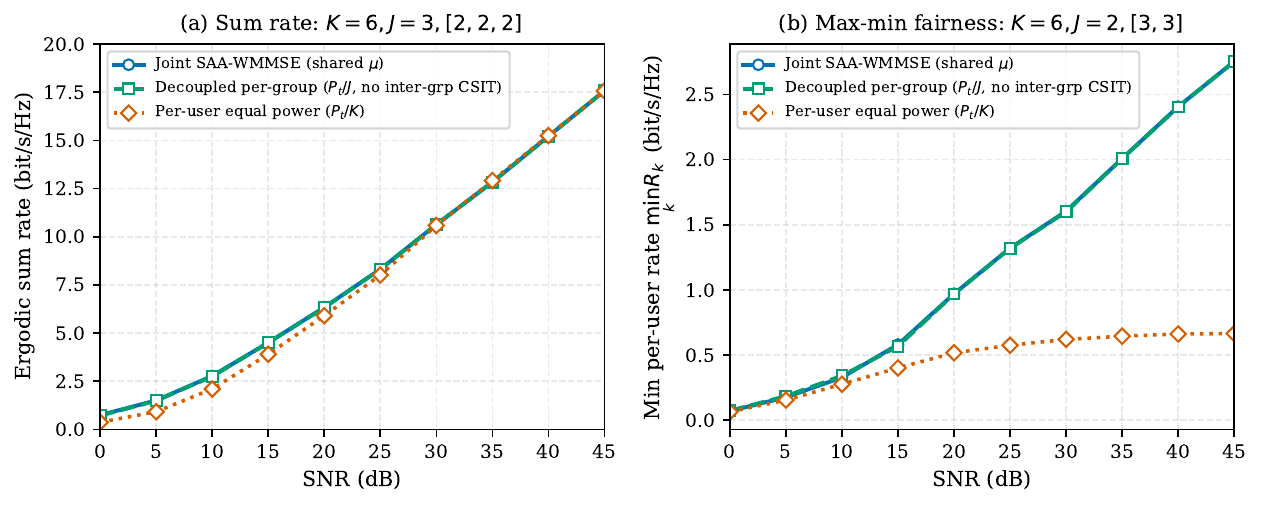}
\caption{Power-allocation comparison under imperfect CSIT ($\sigma_e^2=0.1$): (a) sum rate for $K=6, J=3, [2,2,2]$; (b) max-min fairness for $K=6, J=2, [3,3]$. Decoupled per-group equal power ($P_t/J$, zero inter-group CSIT sharing) virtually overlaps joint SAA-WMMSE for both objectives.}
\label{fig:decoupled}
\end{figure*}

\begin{table}[t]
\centering
\caption{Decoupled Per-Group ($P_t/J$) vs.\ Joint SAA-WMMSE ($\sigma_e^2=0.1$, bit/s/Hz)}
\label{tab:decoupled}
\scriptsize
\setlength{\tabcolsep}{2.2pt}
\begin{tabular}{c | c c c | c c c}
\toprule
SNR & \multicolumn{3}{c|}{Sum Rate ($K=6, J=3, [2,2,2]$)} & \multicolumn{3}{c}{MMF ($K=6, J=2, [3,3]$)} \\
(dB) & Joint $\mu$ & $P_t/J$ & $P_t/K$ & Joint $\mu$ & $P_t/J$ & $P_t/K$ \\
\midrule
$0$  & $0.737$ & $0.711$ & $0.368$ & $0.070$ & $0.073$ & $0.064$ \\
$10$ & $2.769$ & $2.751$ & $2.095$ & $0.328$ & $0.341$ & $0.276$ \\
$20$ & $6.331$ & $6.320$ & $5.898$ & $0.970$ & $0.968$ & $0.517$ \\
$30$ & $10.629$ & $10.627$ & $10.579$ & $1.604$ & $1.600$ & $0.620$ \\
$40$ & $15.210$ & $15.210$ & $15.247$ & $2.406$ & $2.404$ & $0.661$ \\
$45$ & $17.572$ & $17.572$ & $17.571$ & $2.753$ & $2.753$ & $0.665$ \\
\bottomrule
\end{tabular}
\end{table}

Fig.~\ref{fig:decoupled} and Table~\ref{tab:decoupled} highlight a major architectural advantage of grouped RSMA-BIA. Across the entire $0$--$45$~dB range, \textbf{decoupled per-group equal power ($P_t/J$) matches joint shared-$\mu$ SAA-WMMSE within $0.01$~bit/s/Hz for both sum rate ($17.572$ vs.\ $17.572$) and MMF ($2.753$ vs.\ $2.753$)}—meaning that \emph{no cross-group CSIT sharing or global power coupling is needed}. By contrast, fixed per-user equal power ($P_t/K$) collapses under MMF ($0.665$ vs.\ $2.753$~bit/s/Hz at $45$~dB) because it prevents shifting intra-group power into the common stream when the group is overloaded.

\section{Conclusion}
\label{sec:conclusion}

We proposed a grouped $2\times 1$ vector-stream RSMA-BIA framework for $K$-user $2\times 1$ MISO downlinks under imperfect intra-group CSIT, uniting the zero-CSIT inter-group isolation of BIA with the overload-resilient interference management of vector RSMA. By rigorously incorporating the $\frac{1}{J+1}$ supersymbol pre-log normalization and solving the resulting $2\times 2$ MIMO precoding problem via a fast unified SAA-WMMSE algorithm, we established exact sum-DoF ($\frac{2J}{J+1}<2$) and MMF-DoF ($\frac{2}{(J+1)k_{\max}}$) guarantees. Numerical results confirmed that grouped RSMA-BIA cuts supersymbol length by $2\times$--$3\times$ relative to pure BIA while outperforming it across practical SNRs, delivers $7.3\times$--$7.4\times$ MMF gains over grouped no-RSMA in overloaded groups, remains robust up to $\sigma_e^2=0.30$ CSIT error, and achieves near-optimal performance with fully decoupled per-group equal power ($P_t/J$). Extending this vector-stream framework to $M>2$ antennas and joint user-grouping optimization under heterogeneous path losses are compelling directions for future work.

\bibliographystyle{IEEEtran}

\end{document}